\documentclass[a4paper,10pt,conference]{ieeeconf}
\IEEEoverridecommandlockouts
\usepackage{amsmath,amssymb,amsfonts}
\usepackage{mathrsfs}

\usepackage{amsthm}
\usepackage{bm}
\usepackage{booktabs}
\usepackage{graphicx}
\usepackage{flafter}
\usepackage{cite}
\usepackage{url}
\usepackage{tikz}
\usetikzlibrary{arrows.meta,positioning,decorations.pathreplacing}

\usepackage{caption}
\usepackage{titlesec}
\titlespacing*{\section}{0pt}{0pt}{0pt}
\titlespacing*{\subsection}{0pt}{0pt}{0pt}

\newtheoremstyle{compact}
  {0.2cm}
  {0.2cm}
  {\itshape}
  {}
  {\bfseries}
  {}
  {0.5em}
  {}

\theoremstyle{compact}

\newtheorem{proposition}{Proposition}
\newtheorem{theorem}{Theorem}
\newtheorem{corollary}{Corollary}

\newtheorem{assumption}{Assumption}

\title{When Corruption Looks Normal: Identical Inputs, Incompatible Observer Actions}

\author{Aditi Acharya, \textit{Member, IEEE} and Andrew Fleck, \textit{Member, IEEE}
\thanks{\copyright~2027 IEEE.  Personal use of this material is permitted.  Permission from IEEE must be obtained for all other uses, in any current or future media, including reprinting/republishing this material for advertising or promotional purposes, creating new collective works, for resale or redistribution to servers or lists, or reuse of any copyrighted component of this work in other works.}
}
\begin{document}
\maketitle

\begin{abstract}
Observer scheduling can fail before policy design begins: a prescribed
information interface can map histories requiring incompatible next actions to
the same scheduler input. We formalize this failure as
\emph{information--action geometry under causal compression}. Coherent
corruption makes the obstruction physically consequential by allowing a
bounded, diagnostically nominal observer to follow the wrong physical
interface. An exact fiberwise criterion determines whether any deterministic
packet-only scheduler can satisfy all histories, and its minimax value gives
the exact worst-case violation remaining after optimization over the entire
packet-only policy class. Applying the same criterion to the full causal
transcript separates interface-induced conflicts from ambiguity no
deterministic causal scheduler can resolve. Near aliasing imposes a necessary
scheduler sensitivity, while affine gain analysis shows that dynamic stability
can coexist with persistent physical bias.
An exact-truth Europa benchmark makes the physical consequence explicit: a
bounded, nominal-looking observer tracks the wrong interface for $51.2$~km and
reaches $0.748$~km displacement. Exact declared-information matching shows that
identical scheduler inputs can require incompatible gains after optimization
over the packet-only policy class, while causal refinement restores selection
capacity without guaranteeing action realization. Operation IceBridge replays
on real data show that packet-restricted actions can alter subsequent
prediction after later gains and measurements coincide, while coarse tracking
remains apparently normal. Nominal diagnostics and measurement agreement
therefore do not certify decision or dynamical sufficiency. The fundamental limitation lies in whether the information interface preserves distinctions required for acceptable actions, not in the complexity of the policy operating on that interface.
\end{abstract}
\begin{keywords}
information--action geometry, causal compression, information aliasing,
decision sufficiency, observer scheduling, measurement corruption,
information refinement
\end{keywords}

\vspace{-0.3em}
\section{Introduction}
\label{sec:introduction}

\begin{figure}[!t]
\centering
\begin{tikzpicture}[
    x=1cm,
    y=1cm,
    font=\scriptsize,
    flow/.style={
        -{Latex[length=1.5mm]},
        line width=0.55pt
    },
    acceptable/.style={
        line width=2.4pt,
        line cap=round
    },
    guide/.style={
        line width=0.4pt,
        black!30
    },
    selected/.style={
        densely dashed,
        line width=0.65pt
    }
]

\node (h1) at (0.35,2.35) {$h_1$};
\node (h2) at (0.35,1.85) {$h_2$};

\node[
    draw,
    rounded corners=1pt,
    minimum width=0.65cm,
    minimum height=0.48cm,
    line width=0.55pt
] (packet) at (2.00,2.10) {$z$};

\draw[flow]
    (h1.east) -- node[above] {$\pi$} (packet.west);
\draw[flow]
    (h2.east) -- node[below] {$\pi$} (packet.west);

\node[anchor=south] at (2.00,2.43) {shared packet};

\node (action) at (5.30,2.10) {$\theta=\mathcal S(z)$};

\draw[flow]
    (packet.east) --
    node[above] {scheduler}
    (action.west);

\draw[flow]
    (action.south) --
    (5.30,1.57) --
    (2.35,1.57) --
    (2.35,1.28);

\node[anchor=west] at (2.52,1.20) {illustrative choice};

\node[anchor=east] at (1.15,0.82) {$\mathfrak A(h_1)$};
\node[anchor=east] at (1.15,0.30) {$\mathfrak A(h_2)$};

\draw[guide] (1.40,0.82) -- (5.55,0.82);
\draw[guide] (1.40,0.30) -- (5.55,0.30);

\draw[acceptable] (1.75,0.82) -- (2.95,0.82);
\draw[acceptable] (4.00,0.30) -- (5.25,0.30);

\draw[selected] (2.35,1.28) -- (2.35,0.03);

\draw[
    draw=black,
    fill=white,
    line width=0.65pt
] (2.35,0.82) circle[radius=1.8pt];

\node[
    fill=white,
    inner sep=0.5pt
] at (2.35,0.30) {$\times$};

\node[anchor=west] at (5.75,0.82) {requirement met};
\node[anchor=west] at (5.75,0.30) {requirement violated};

\draw[flow]
    (1.40,-0.08) -- (5.65,-0.08)
    node[right] {$\Theta$};

\node[anchor=north] at (3.95,-0.36) {
    $\displaystyle
    \forall\theta\in\Theta,\quad
    \theta\notin\mathfrak A(h_1)
    \ \text{or}\
    \theta\notin\mathfrak A(h_2)$
};

\end{tikzpicture}
\caption{\textbf{Decision-relevant aliasing.}
Histories $h_1$ and $h_2$ share the same declared packet $z$, so any
deterministic packet-restricted scheduler must assign them the same action
$\theta=\mathcal S(z)$. If their acceptable-action sets are disjoint, no common
action can satisfy both histories. The marker shows one illustrative
common action.}
\label{fig:mechanism}
\end{figure}
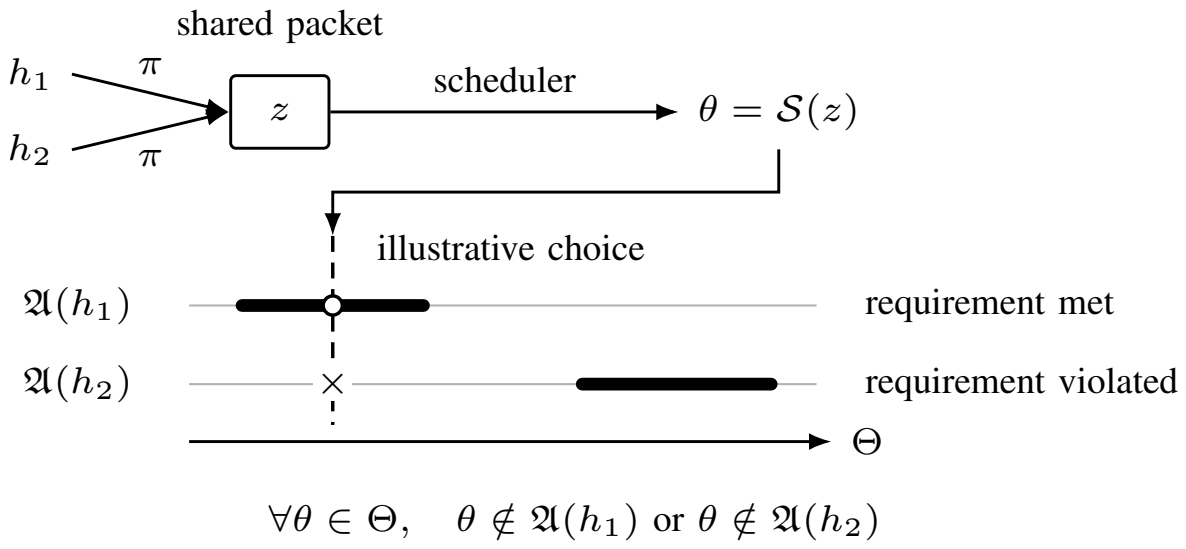

Configurable observers regulate how strongly incoming measurements correct a
prediction~\cite{petri2025hybrid}. Aggressive correction can improve tracking
but increase noise sensitivity, while conservative correction reduces that
sensitivity at the cost of slower response~\cite{ahrens2009switched}. The
scheduler can resolve this tradeoff only if its information separates
situations requiring different actions~\cite{jong2005state,chrisman1992perceptual}.
A coherent false return can violate that premise: a bounded observer may follow
a temporally plausible non-target interface while declared diagnostics remain
largely nominal. The resulting question is upstream of tuning. \textbf{Does the
declared information distinguish histories that require incompatible next
actions?} 
At a fixed decision time, histories mapped to packet $z$ form a fiber
$\mathcal H_\pi(z)$. Let $\Theta$ be the prescribed action family and
$\mathfrak A(h)$ the nonempty acceptable-action set for history $h$. Our main result, Theorem~\ref{thm:decision_sufficiency}, shows that
a deterministic packet-restricted scheduler satisfying every
next-action requirement exists if and only if
\[
\bigcap_{h\in\mathcal H_\pi(z)}\mathfrak A(h)\neq\varnothing
\]
on every realized fiber. An empty intersection forces every deterministic
packet-only rule to fail on at least one history. The resulting fiberwise
obstruction is illustrated in Fig.~\ref{fig:mechanism}.

The associated minimax value gives the exact worst-case violation over all
packet-only deterministic schedulers. Information-based complexity provides a
parallel in which restricted information imposes algorithm-independent
limits~\cite{traub1992perspectives}.
History dependence changes the information interface rather than removing the
feasibility question. The paper makes three contributions:
\begin{itemize}
\item \textbf{Failure can precede the algorithm.} We give an exact fiberwise
feasibility criterion and the optimal worst-case violation over the entire
deterministic packet-only policy class. A causal repair boundary and
near-aliasing result determine when richer information can help and the
sensitivity a successful Lipschitz scheduler must supply.
\item \textbf{Recovery without realization.} A causal refinement may
restore selection capacity without the prescribed action map realizing
an acceptable decision.
\item \textbf{Hidden dynamical consequences.} Europa shows bounded,
nominal-looking wrong-interface tracking reaching $0.748$~km displacement.
IceBridge replays show that packet-restricted actions can leave downstream
prediction effects under identical later measurements while tracking appears
normal.
\end{itemize}

\section{Related Work}
\label{sec:related}

Information-state methods construct recursive representations sufficient
for prediction and dynamic programming, with approximate variants providing
performance guarantees~\cite{subramanian2022approximate,dave2025approximate}.
MDP abstraction studies preservation of optimal behavior~\cite{li2006unified},
while policy-irrelevance abstractions preserve an optimal decision
rule~\cite{jong2005state}. Our criterion instead requires every information
fiber to admit a common acceptable action under a fixed interface, action
family, and history-dependent requirements. When
$\bar J(h)=\min_{\theta\in\Theta}J(h,\theta)$, this reduces to
common-optimal-action preservation. The general formulation requires no
Markov model, reward, transition kernel, or Bellman recursion.

Switched-gain~\cite{ahrens2009switched}, hysteretic
~\cite{alessandri2022hysteresis}, and multi-observer
architectures~\cite{petri2025hybrid} select among observer configurations.
Our question arises earlier: does the supplied information distinguish
histories requiring different actions? Memory, mode variables, or parallel
estimates can escape a packet-level obstruction only by preserving
distinctions discarded by the original packet. Broadening the action
family instead changes the feasible decision set. Credibility~\cite{ge2023credibility}, consistency monitoring
~\cite{dunik2018consistency}, and introspective perception
~\cite{rabiee2023introspective} assess mismatch, uncertainty, or failure
risk. Diagnosability and attack-detection theories instead examine
fault, mode, or adversarial-input detection and identification
~\cite{sampath1995diagnosability,pasqualetti2013attack}.
We ask if acceptable next-action selection requires a distinction absent
from the declared diagnostics. Lin and Wonham study partial-observation supervisory control, requiring
observation-equivalent event histories to support consistent
enable--disable decisions under a formal-language specification
~\cite{lin1988observability}. Our setting shares this partial-information
decision structure but tests fibers for common acceptable observer
actions, quantifies the induced minimax violation, and distinguishes
interface-induced loss from ambiguity already present in the causal
transcript. The object is decision sufficiency under causal compression,
not recursive supervisor synthesis. Perceptual aliasing in reinforcement learning describes distinct
situations with identical immediate percepts but different required
responses~\cite{chrisman1992perceptual}. Our causal boundary first
asks if the necessary distinction survives in the full causal
transcript. If absent, no deterministic history-dependent scheduler
can recover it. If present, representation and action realization
remain separate requirements. Inverse reconstruction exhibits a
distinct accuracy--stability limitation~\cite{gottschling2025troublesome}.
Our near-aliasing result instead relates scheduler-visible packet
separation to required action separation. Vanishing packet distances with action-set separation bounded away from
zero force unbounded Lipschitz sensitivity.
\section{Problem Formulation}
\label{sec:problem}
We formulate configurable-observer scheduling as \emph{information--action
geometry under causal compression}.
\emph{Coherent corruption} is a structured false measurement sequence that
remains temporally consistent and physically plausible under the declared
diagnostics while representing a non-target physical candidate. A measurement
candidate is a plausible upstream observation. Its physical identity is the
interface or reflector that generated it. Such corruption can conceal decision-relevant distinctions. At decision time $k$, the current observation is processed using $\theta_k$.
The selected configuration $\theta_{k+1}$ applies to the next update. In
native operation, a prescribed deterministic observer produces
\begin{equation}
 (\xi_k^+,z_k)=F_E(\xi_k^-,u_k,y_k,\theta_k),\qquad
 \hat x_{k\mid k}=H_E(\xi_k^+).
\label{eq:general_observer_update}
\end{equation}
Here $\xi_k^-$ and $\xi_k^+$ are the pre- and post-update internal states,
and $u_k$ is the known input. The estimate and packet arise from the same
causal observer process, but $z_k$ need not contain or determine
$\hat x_{k\mid k}$. A packet-restricted scheduler acts on $z_k$. The
estimate and other internal state variables are not separate inputs unless
included in that packet. In the controlled Europa audit of Section~VI-C, ocean and internal-reflector
histories receive the same imposed 19-field packet despite distinct inherited
estimates and truth. Their tested acceptable gain sets are disjoint. Packet
equality is imposed at the scheduler gate, not claimed realizable through the
unchanged native front end. 

Let $\mathcal H_k$ contain complete admissible history prefixes through time
$k$ used to evaluate the decision requirements, including latent conditions,
candidate identity, disturbances, measurement modes, runtime signals, and
evaluation truth when available. These histories determine the requirements but
are not assumed to be available to the scheduler. Let
$\mathcal I_k$ be the space of full causal transcripts at the scheduler
gate, containing the packet actually delivered there, causal observations,
known inputs and declared context through time $k$, applied configurations
through $\theta_k$, and fixed initialization. Runtime quantities determined
from these inputs are functions of the transcript. Define
\begin{equation}
 \begin{aligned}
  \eta_k&:\mathcal H_k\to\mathcal I_k,\qquad
  \psi_k:\mathcal I_k\to\mathcal Z,\\
  \pi_k&:=\psi_k\circ\eta_k:\mathcal H_k\to\mathcal Z.
 \end{aligned}
\label{eq:causal_compression}
\end{equation}
A physical distinction may be absent from $\eta_k(h)$ or survive causally but
be discarded by $\pi_k(h)$. Equal causal transcripts give equal packets and,
with fixed initialization, equal observer estimates. Equal packets need not
give equal transcripts or estimates. For the controlled Europa audit, distinguish the native transcript
$\eta_k^{\rm native}$ from the scheduler-gate transcript
$\eta_k^{\rm gate}=(\eta_k^{\rm native},z_k^{\rm delivered})$.
Here $\eta_k=\eta_k^{\rm gate}$ and $\pi_k$ extracts the delivered
packet. This defines a causal compression at the controlled gate, not
realizability of the override from the unmodified native transcript.
Write $\eta=\eta_k$ and $\pi=\pi_k$ at this fixed decision time.
The certificates concern next-action selection, not recursive feasibility.
For each realized packet $z$, define its declared-information fiber
\begin{equation}
 \mathcal H_\pi(z):=\{h\in\mathcal H_k:\pi(h)=z\}.
\label{eq:information_fiber}
\end{equation}
Let $\Theta$ be a nonempty compact subset of a normed action space with
norm $\|\cdot\|$. A deterministic packet-restricted scheduler
$\mathcal S:\mathcal Z\to\Theta$ selects
$\theta_{k+1}(h)=\mathcal S(\pi(h))$ for $h\in\mathcal H_k$.
Histories sharing a packet receive one action. Let $J(h,\theta)$ be a
finite-valued next-action cost, continuous in $\theta$, and $\bar J(h)$ a
prespecified finite requirement. The cost may include a fixed finite bank of
admissible one-step continuations. Inherited estimation error, latent
conditions, or evaluation truth can make acceptable actions differ between
histories sharing a packet. Define
\begin{equation}
 \mathfrak A(h):=\{\theta\in\Theta:J(h,\theta)\leq\bar J(h)\}.
\label{eq:acceptable_action_set}
\end{equation}
\begin{assumption}[Individual next-action feasibility]
\label{ass:individual_feasibility}
$\mathfrak A(h)\neq\varnothing$ for every $h\in\mathcal H_k$.
\end{assumption}
\emph{Decision-relevant aliasing} depends jointly on the information
interface, admitted actions, and history-dependent requirements.
\section{Decision Sufficiency Under Causal Compression}
\label{sec:decision_sufficiency}
\subsection{Exact Feasibility and Minimax Violation}
Define $g(h,\theta):=[J(h,\theta)-\bar J(h)]_+$, with
$[a]_+:=\max\{a,0\}$, and the smallest worst-case violation on a fiber
\begin{equation}
 \mathcal V(z):=\inf_{\theta\in\Theta}
 \sup_{h\in\mathcal H_\pi(z)}g(h,\theta).
\label{eq:fiber_violation}
\end{equation}
\begin{theorem}[Exact decision value of an information interface]
\label{thm:decision_sufficiency}
Under Assumption~\ref{ass:individual_feasibility}, the following hold.
\emph{(i) Feasibility.} There exists a deterministic packet-restricted scheduler
satisfying $\mathcal S(\pi(h))\in\mathfrak A(h)$ for every $h\in\mathcal H_k$
if and only if
\begin{equation}
 \bigcap_{h\in\mathcal H_\pi(z)}\mathfrak A(h)\neq\varnothing
 \qquad\forall z\in\pi(\mathcal H_k).
\label{eq:decision_sufficiency}
\end{equation}
\emph{(ii) Exact decision value.} $\mathcal V(z)=0$ exactly when the fiber
admits a common acceptable action. Moreover,
\begin{equation}
\begin{aligned}
 \mathcal V_\pi^\star
 &:=\inf_{\mathcal S:\mathcal Z\to\Theta}
       \sup_{h\in\mathcal H_k}g(h,\mathcal S(\pi(h)))\\
 &=\sup_{z\in\pi(\mathcal H_k)}\mathcal V(z).
\end{aligned}
\label{eq:global_minimax_value}
\end{equation}
Thus a realized fiber exhibits decision-relevant aliasing exactly when
$\mathcal V(z)>0$.
\emph{(iii) Finite certificates.} For every realized $z$ and every
$0\leq\tau<\mathcal V(z)$, there is a nonempty finite
$F\subseteq\mathcal H_\pi(z)$ such that
\begin{equation}
 \min_{\theta\in\Theta}\max_{h\in F}g(h,\theta)>\tau.
\label{eq:finite_witness}
\end{equation}
\end{theorem}
\begin{proof}
Write $F_z:=\mathcal H_\pi(z)$ and
$\phi_z(\theta):=\sup_{h\in F_z}g(h,\theta)$.
A packet rule assigns one action per realized fiber. Selecting from each
acceptable-set intersection proves (i), with arbitrary values on unrealized
packets. Each $g(h,\cdot)$ is continuous and nonnegative, so $\phi_z$ is
lower semicontinuous, possibly $+\infty$, and attains its infimum on compact
$\Theta$. Hence $\mathcal V(z)=0$ exactly when an attaining action belongs
to every $\mathfrak A(h)$ on the fiber. For any packet rule,
\[
 \sup_h g(h,\mathcal S(\pi(h)))
 =\sup_z\phi_z(\mathcal S(z))\geq\sup_z\mathcal V(z).
\]
Selecting a fiberwise minimizer for each realized packet gives equality,
including for extended-real values, proving (ii).
For (iii), fix $0\leq\tau<\mathcal V(z)$. The relatively open sets
$U_h:=\{\theta:g(h,\theta)>\tau\}$ cover $\Theta$. A finite subcover,
indexed by $F\subseteq F_z$, gives
$\max_{h\in F}g(h,\theta)>\tau$ for all $\theta$.
Continuity and compactness make its attained minimum strictly greater
than $\tau$, proving~\eqref{eq:finite_witness}.
\end{proof}
Finite certificates establish obstruction, not unseen-history feasibility.
The minimax identity concerns unrestricted deterministic rules and need not
hold under regularity restrictions. For $\bar J(h)=\min_{\theta\in\Theta}J(h,\theta)+\varepsilon_R$,
$\mathcal V_\pi^\star$ measures worst-case violation beyond the allowance.

\subsection{Causal Repair Boundary}
For causal repair, define the full-transcript fiber
$\mathcal H_\eta(i):=\{h\in\mathcal H_k:\eta(h)=i\}$.
An insufficient declared fiber is \emph{interface-induced} relative to $\eta$
if every causal subfiber it contains admits a common acceptable action.
Otherwise it is \emph{causally irreparable}.
\begin{corollary}[Causal repair boundary]
\label{prop:causal_repair_boundary}
A deterministic full-transcript scheduler satisfying every history exists if
and only if
\begin{equation}
 \bigcap_{h\in\mathcal H_\eta(i)}\mathfrak A(h)\neq\varnothing
 \qquad\forall i\in\eta(\mathcal H_k).
\label{eq:causal_sufficiency}
\end{equation}
An interface-induced fiber admits a set-theoretic causal repair. No
deterministic causal scheduler can repair a causally irreparable fiber,
regardless of memory dimension.
\end{corollary}
\begin{proof}
Since $\pi=\psi\circ\eta$, every packet fiber is a union of causal fibers
$\mathcal H_\eta(i)$. A full-transcript rule assigns one action to each
causal fiber. Selection from its acceptable-set intersection gives
sufficiency, while an empty intersection precludes feasibility.

\end{proof}
Recurrence requires retained causal distinctions and acceptable selection.

\subsection{Near-Aliasing Sensitivity}
Equip the declared packet space $\mathcal Z$ with a fixed metric
$d_{\mathcal Z}$. For nonempty $B,C\subseteq\Theta$, define
$\operatorname{dist}(B,C):=\inf_{b\in B,\,c\in C}\|b-c\|$, using
the action norm from Section~\ref{sec:problem}. For
$h_1,h_2\in\mathcal H_k$, define
\begin{equation}
\begin{aligned}
 \Delta_{\mathcal Z}(h_1,h_2)
 &:=d_{\mathcal Z}(\pi(h_1),\pi(h_2)),\\
 \Delta_{\mathcal A}(h_1,h_2)
 &:=\operatorname{dist}(\mathfrak A(h_1),\mathfrak A(h_2)).
\end{aligned}
\label{eq:information_action_separation}
\end{equation}
Acceptable sets are nonempty and compact, so disjoint sets have positive action
separation.
\begin{theorem}[Information--action separation under near aliasing]
\label{thm:information_action_separation}
If an $\ell_{\mathcal S}$-Lipschitz scheduler is acceptable for both
histories $h_1,h_2$, then
\begin{equation}
 \Delta_{\mathcal A}(h_1,h_2)
 \leq\ell_{\mathcal S}\Delta_{\mathcal Z}(h_1,h_2).
\label{eq:lipschitz_separation_condition}
\end{equation}
Consequently, every $\ell_{\mathcal S}$-Lipschitz scheduler acceptable
for all $h\in\mathcal H_k$ satisfies
\begin{equation}
 \ell_{\mathcal S}\geq\Gamma_\pi
 :=\sup_{h_1,h_2\in\mathcal H_k}
 \frac{\Delta_{\mathcal A}(h_1,h_2)}{\Delta_{\mathcal Z}(h_1,h_2)},
\label{eq:required_scheduler_sensitivity}
\end{equation}
where the ratio is $+\infty$ for
$\Delta_{\mathcal Z}=0<\Delta_{\mathcal A}$ and zero when both vanish.
\end{theorem}
\begin{proof}
For $\theta_i=\mathcal S(\pi(h_i))\in\mathfrak A(h_i)$,
$\Delta_{\mathcal A}\leq\|\theta_1-\theta_2\|
\leq\ell_{\mathcal S}\Delta_{\mathcal Z}$.
If the rule is acceptable globally, take the supremum over all pairs.

\end{proof}
Exact collisions with separated acceptable sets, or vanishing packet
distances with persistent action separation, exclude finite Lipschitz
sensitivity. The condition is only necessary, since higher-order fiber
conflicts can persist even when $\Gamma_\pi=0$.

\subsection{Information Refinement}
An interface $\widetilde\pi$ refines $\pi$ when $\pi=q\circ\widetilde\pi$ for
some map $q$.
For $\widetilde\pi=(\pi,\rho)$ with $\rho:\mathcal H_k\to\mathcal R$, define
\begin{equation}
 \mathcal H_\pi(z,s):=\{h\in\mathcal H_\pi(z):\rho(h)=s\}
\label{eq:refined_fiber}
\end{equation}
and
\begin{equation}
 \mathcal V_\rho(z):=
 \sup_{s\in\rho(\mathcal H_\pi(z))}
 \inf_{\theta\in\Theta}\sup_{h\in\mathcal H_\pi(z,s)}g(h,\theta).
\label{eq:refined_violation}
\end{equation}
Each refined fiber is contained in its parent, so
$\mathcal V_\rho(z)\leq\mathcal V(z)$. For a prescribed tolerance $\tau\geq0$,
a conflict is resolved at level $\tau$ exactly when
$\mathcal V_\rho(z)\leq\tau<\mathcal V(z)$. Compactness guarantees a common
action with violation at most $\tau$ on each refined fiber.
Causal realization requires both $\pi=\psi\circ\eta$ and
$\rho=\varphi\circ\eta$. In Europa, $\eta$ is the controlled scheduler-gate
transcript, not the unmodified native transcript. Information capacity
alone does not guarantee acceptable action realization.

\section{Scalar Causal Refinement and Linear Realization}
\label{sec:regulation}
\label{sec:linear}
We examine a scalar causal refinement and affine observer gains.
\subsection{Scalar Memory and Gain Selection}
With causal context $\chi_k$, oriented diagnostics give
\begin{equation}
\begin{aligned}
 d_k&=D\!\left(\Phi(z_k,\xi_k^-,\xi_k^+,u_k,y_k,\chi_k)\right)\in[0,1],\\
 r_{k+1}&=F_r(r_k,d_k),\qquad \theta_{k+1}=\mathcal A(r_{k+1}).
\end{aligned}
\label{eq:general_regulation}
\end{equation}
Larger $d_k$ denotes degradation. Update $k$ uses $\theta_k$, while
$\theta_{k+1}$ applies next. The scalar is not a calibrated probability
or physical-identity estimate.

Assume $d_k=\bar d(z_k)$. In the tested scalar-only interface
$\pi_d=d_k$, and prior delivered evidence determines $r_k$ from common
initialization $r_0\in[0,1]$. Thus $(\pi_d,r_k)$ and $(\pi,r_k)$ refine their respective
interfaces through the scheduler-gate transcript. For
$0<\alpha,\beta\leq1$, use
\begin{equation}
\begin{aligned}
 r_{k+1}=F_r(r_k,d_k)&=\alpha(1-d_k)+c(d_k)r_k,\\
 c(d)&=(1-d)(1-\alpha)+d(1-\beta).
\end{aligned}
\label{eq:reliability}
\end{equation}
The endpoints $r=1,0$ denote scheduling modes, not physical correctness.
The map $F_r$ preserves $[0,1]$, is nondecreasing in $r$ and strictly decreasing in $d$,
and satisfies $0\leq c(d)\leq\bar c:=1-\min\{\alpha,\beta\}<1$.
Under common future evidence,
$\Delta r_k:=r_k^{(1)}-r_k^{(2)}$ satisfies, for $n\geq1$,
\begin{equation}
\begin{aligned}
 \Delta r_{k+n}&=\left(\prod_{i=k}^{k+n-1}c(d_i)\right)\Delta r_k,\\
 |\Delta r_{k+n}|&\leq\bar c^n|\Delta r_k|.
\end{aligned}
\label{eq:history_separation}
\end{equation}
Historical separation persists over finite intervals with nonzero factors,
but has no uniform positive lower bound.

For $L_{\rm nom}\neq L_{\rm rob}$, set
$\Delta L:=L_{\rm nom}-L_{\rm rob}$ and
$L_{k+1}=L_{\rm rob}+r_{k+1}\Delta L$.
Since $\|L(r_1)-L(r_2)\|=|r_1-r_2|\,\|\Delta L\|$, distinct
coordinates give distinct, not necessarily acceptable, gains.

\subsection{Dynamic Admissibility Under Coherent Corruption}
Consider
\begin{subequations}
\label{eq:linear_model}
\begin{align}
 x_k&=Ax_{k-1}+w_{k-1},& y_k&=Cx_k+\delta_k+v_k,\\
 \hat x_{k\mid k-1}&=A\hat x_{k-1\mid k-1},\\
 \hat x_{k\mid k}&=\hat x_{k\mid k-1}+L(r_k)\nu_k,
\end{align}
\end{subequations}
where $\nu_k=y_k-C\hat x_{k\mid k-1}$ and $\delta_k$ is structured
measurement corruption. For $e_k:=x_k-\hat x_{k\mid k}$ and
$\omega_k:=\operatorname{col}(w_{k-1},\delta_k,v_k)$, the error obeys
\begin{equation}
 e_k=A_e(r_k)e_{k-1}+G(r_k)\omega_k,
\label{eq:linear_error_dynamics}
\end{equation}
where
\begin{equation}
\begin{aligned}
 A_e(r)&=(I-L(r)C)A,\\
 A_{\rm rob}&:=A_e(0),\qquad A_{\rm nom}:=A_e(1),\\
 G(r)&=\begin{bmatrix}I-L(r)C&-L(r)&-L(r)\end{bmatrix}.
\end{aligned}
\label{eq:error_and_disturbance_matrices}
\end{equation}
The common-quadratic certificate reduces to the affine endpoints
~\cite{shorten2007stability}.
\begin{theorem}[Uniform stability under admissible scheduling]
\label{thm:uniform_stability}
Suppose $P,Q\succ0$ satisfy $A_i^\top PA_i-P\preceq-Q$ for
$i\in\{\mathrm{nom},\mathrm{rob}\}$. Then
$A_e(r)^\top PA_e(r)-P\preceq-Q$ for every $r\in[0,1]$.
With $\|e\|_P:=\sqrt{e^\top Pe}$, define
\begin{equation}
\begin{aligned}
 q&:=\lambda_{\min}(P^{-1/2}QP^{-1/2}),\\
 \lambda&:=\sqrt{1-q}<1,\\
 \overline G_P&:=\sup_{r\in[0,1]}\|P^{1/2}G(r)\|_2.
\end{aligned}
\label{eq:uniform_stability_constants}
\end{equation}
The unforced error dynamics are uniformly exponentially stable for every
sequence $r_k\in[0,1]$, and
\begin{equation}
 \|e_k\|_P\leq\lambda^k\|e_0\|_P
 +\overline G_P\sum_{j=1}^k\lambda^{k-j}\|\omega_j\|_2.
\label{eq:uniform_disturbance_convolution}
\end{equation}
\end{theorem}
\begin{proof}
For $D_A=A_{\rm nom}-A_{\rm rob}$, affinity gives
\begin{equation}
\begin{aligned}
 A_e(r)^\top PA_e(r)
 &=rA_{\rm nom}^\top PA_{\rm nom}\\
 &\quad +(1-r)A_{\rm rob}^\top PA_{\rm rob}\\
 &\quad -r(1-r)D_A^\top PD_A\preceq P-Q.
\end{aligned}
\label{eq:convexity_identity}
\end{equation}
Thus $q\in(0,1]$ and $\|A_e(r)e\|_P\leq\lambda\|e\|_P$.
Iteration of the resulting disturbed one-step norm bound gives
\eqref{eq:uniform_disturbance_convolution}.
\end{proof}

\begin{corollary}[Stable biased equilibrium under coherent corruption]
\label{cor:coherent_corruption_equilibrium}
Under the hypotheses of Theorem~\ref{thm:uniform_stability}, fix $r\in[0,1]$,
set $w_{k-1}=v_k=0$, and let $\delta_k=\bar\delta$. The error converges to the
unique equilibrium
\begin{align}
 e^\star(r)&=-(I-A_e(r))^{-1}L(r)\bar\delta,
\label{eq:coherent_corruption_equilibrium}\\
 e_k-e^\star(r)&=A_e(r)^k(e_0-e^\star(r))\longrightarrow0.
\label{eq:coherent_corruption_convergence}
\end{align}
The equilibrium is nonzero exactly when $L(r)\bar\delta\neq0$, despite
exponential stability. When the offset represents a coherent non-target
return, stable convergence need not recover the intended physical interface.
\end{corollary}
\begin{proof}
Schur stability makes $I-A_e(r)$ invertible. Solving the forced fixed-point
equation and subtracting the equilibrium gives the result.
\end{proof}

The fixed-time result alone gives no downstream bound. Consider a matched
single intervention.

\begin{proposition}[Conditional downstream footprint of an aliased gain]
\label{prop:conditional_downstream_footprint}
Let $h_1,h_2$ share the packet at time $k$, and use
$L(r)=L_{\rm rob}+r\Delta L$ for $r$ in compact
$\mathcal R\subseteq[0,1]$. Let
$B_i:=\{q\in\mathcal R:L(q)\in\mathfrak A(h_i)\}$ be nonempty and
compact, with $\delta:=\operatorname{dist}(B_1,B_2)>0$ in the scalar
absolute-value metric. Fix $H\geq1$. For each history $i$, compare the
gains $L(r)$ and $L(q_i)$ at update $k+1$ from the same inherited estimate
and measurement. Subsequent measurements coincide through $k+H+1$.
Later gains $L_t^{(i)}$, $t=k+2,\ldots,k+H$, coincide within each
comparison. Both continuations are fixed independently of $r,q_i$
and may differ across histories.
Let $\nu_{k+1}^{(i)}$ denote their common pre-correction innovation and set
\begin{equation}
\begin{aligned}
 v_i&:=\Delta L\,\nu_{k+1}^{(i)},\quad
 D_t^{(i)}:=(I-L_t^{(i)}C)A,\\
 \mathcal O_{i,H}&:=\operatorname{col}\!\left(
 CA,\ CA D_{k+2}^{(i)},\ldots,
 CA D_{k+H}^{(i)}\cdots D_{k+2}^{(i)}\right),\\
 \gamma_i&:=\|\mathcal O_{i,H}v_i\|_2.
\end{aligned}
\label{eq:conditional_footprint_signature}
\end{equation}
For $H=1$, $\mathcal O_{i,H}=CA$. If $\gamma_1,\gamma_2>0$, then
all common packet-selected $r\in\mathcal R$ satisfy
\begin{equation}
\max_{i=1,2}\ \inf_{q_i\in B_i}
\big\|\Delta\boldsymbol\nu_{i,k+2:k+H+1}(r,q_i)\big\|_2
\geq\frac{\gamma_1\gamma_2}{\gamma_1+\gamma_2}\,\delta>0.
\label{eq:conditional_footprint_bound}
\end{equation}
Here $\Delta\boldsymbol\nu$ stacks subsequent innovation differences
between the two continuations.
\end{proposition}
\begin{proof}
The post-intervention difference is $g_{k+1}^{(i)}=(r-q_i)v_i$.
Common later measurements and gains give
$\Delta\boldsymbol\nu_i=-(r-q_i)\mathcal O_{i,H}v_i$.
Let $a_i:=\operatorname{dist}(r,B_i)$. The left side equals
$M:=\max\{\gamma_1a_1,\gamma_2a_2\}$, while the triangle inequality
gives $\delta\leq a_1+a_2\leq M(\gamma_1^{-1}+\gamma_2^{-1})$.
The claimed bound follows.
\end{proof}
A nonzero innovation difference need not increase squared-innovation cost.
The condition $\gamma_i>0$ is not asserted for the experiments.
Theorem~\ref{thm:uniform_stability} excludes prediction-only transitions
under missingness.
\section{Experimental Evaluation: When Corruption Looks Normal}
\label{sec:evaluation}
The evaluation follows the information pathway from physical ambiguity to decision feasibility and dynamical consequence. Europa supplies exact truth and controlled matched histories. IceBridge tests
information-constrained actions and downstream prediction on real data.
\subsection{Decision Cost and Information Limits}
Europa is a reduced-order exact-truth radar benchmark
~\cite{blankenship2024reason,kalousova2017attenuation,levin2026europa}.
IceBridge uses a processed reference, not verified physical identity
~\cite{paden2014l1b,paden2010l2}. The tested gains are
\begin{equation}
\begin{aligned}
\mathcal R_G&:=\{j/1000\}_{j=0}^{1000},\\
\Theta_G&:=\{L(r):r\in\mathcal R_G\},
\end{aligned}
\label{eq:empirical_gain_grid}
\end{equation}
with no between-grid certification. The cost
$J=e_b^2+(5\,\mathrm{km}\,e_g)^2$, where $e_b$ and $e_g$ are depth and
gradient errors, uses Europa truth or the IceBridge processed reference. Let
$J_G^\star(h):=\min_{q\in\mathcal R_G}J(h,L(q))$ and define
\begin{equation}
\begin{aligned}
R(h,r)
&:=J(h,L(r))-J_G^\star(h),\\
\widehat{\mathfrak A}(h)
&:=\bigl\{r\in\mathcal R_G:
R(h,r)\leq\varepsilon_R+\tau_{\rm num}\bigr\}.
\end{aligned}
\label{eq:empirical_regret_acceptability}
\end{equation}
Here $\varepsilon_R=10^{-4}\,\mathrm{km}^2$ and
$\tau_{\rm num}=10^{-12}\,\mathrm{km}^2$. All histories are individually
feasible. For packet group $\widehat{\mathcal H}_i$, define
\begin{equation}
\begin{aligned}
\widehat{\mathcal V}_i
&:=\min_{r\in\mathcal R_G}
   \max_{h\in\widehat{\mathcal H}_i}\\
&\qquad
   [R(h,r)-\varepsilon_R-\tau_{\rm num}]_+,\\
\widehat{\mathcal V}_{\pi,G}^{\star}
&:=\max_i\widehat{\mathcal V}_i .
\end{aligned}
\label{eq:empirical_decision_value}
\end{equation}
Independent optimization within each packet measures information capacity,
not the performance of a prescribed gain law.
\begin{figure*}[!t]
\centering
\includegraphics[width=0.98\textwidth]{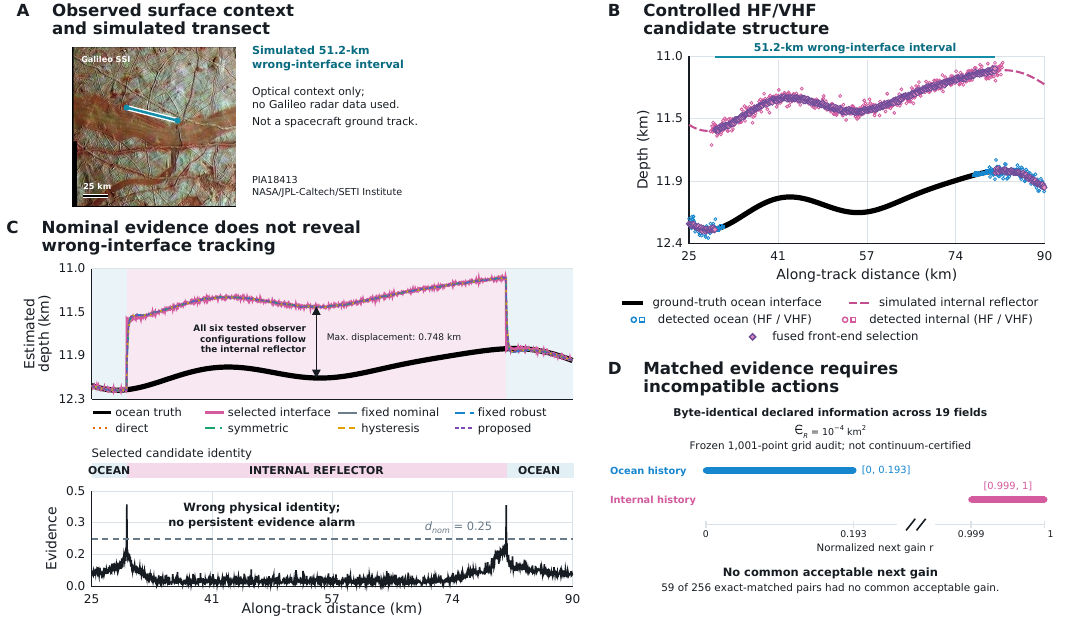}
\caption{\textbf{Coherent corruption can conceal the physical identity
required for acceptable observer action.}
\textbf{(A)} Galileo SSI surface context (PIA18413,
NASA/JPL-Caltech/SETI Institute)~\cite{nasa2014pia18413}.
The $51.2$-km segment is not a Galileo radar observation or ground track.
\textbf{(B)} Controlled HF/VHF candidate structure and front-end selection
of the coherent internal reflector over the marked interval.
\textbf{(C)} Six tested configurations remain bounded during $51.2$~km
of wrong-interface tracking, with depth errors above $0.5$~km reaching
$0.748$~km and no persistent declared alarm.
\textbf{(D)} A separately constructed pair shares a byte-identical
19-field scheduler packet but has disjoint acceptable grid actions,
$[0,0.193]\cap\mathcal R_G$ and $[0.999,1]\cap\mathcal R_G$,
at $\varepsilon_R=10^{-4}\,\mathrm{km}^2$.
Across the $256$ retained matched fibers, $59$ admit no common acceptable
grid action.}
\label{fig:europa_aliasing}
\end{figure*}
\subsection{Europa Mechanism: A Nominal-Looking False Candidate}
The front end selects a coherent internal reflector despite available ocean
returns [Fig.~\ref{fig:europa_aliasing}\textbf{(B)}]. Five distinct observer
implementations remain bounded and nominal-looking while tracking the wrong
interface for $51.2$~km, reaching $0.748$~km displacement
[Fig.~\ref{fig:europa_aliasing}\textbf{(C)}]. Bounded dynamics and nominal
diagnostics do not certify physical correctness.
\subsection{Europa Decision Consequence: Identical Inputs, Incompatible Gains}
A separate controlled construction copies the 19-field packet across each
ocean/internal-reflector pair while preserving branch-specific estimates and
truth. The imposed $\pi$ is not the native front-end map, and native joint
realizability is not asserted. Each of $256$ packets is shared by two histories
without conflict-based filtering. The packet contains measurements, availability,
evidence, predictions, and candidate diagnostics, but excludes physical identity
and truth. For the displayed witness,
\begin{equation}
\begin{aligned}
\widehat{\mathfrak A}(h_{\rm ocean})
&=[0,0.193]\cap\mathcal R_G,\\
\widehat{\mathfrak A}(h_{\rm internal})
&=[0.999,1]\cap\mathcal R_G.
\end{aligned}
\label{eq:europa_extremal_action_sets}
\end{equation}
The sets are disjoint [Fig.~\ref{fig:europa_aliasing}\textbf{(D)}], forcing
a requirement violation for any packet-only scheduler over $\Theta_G$.
This occurs in $59/256$ fibers, with $197$ feasible. From
\eqref{eq:empirical_decision_value},
\begin{equation}
\widehat{\mathcal V}_{\pi,G}^{\star}
\approx4.2207\times10^{-4}\,\mathrm{km}^2.
\label{eq:europa_packet_minimax}
\end{equation}

\subsection{Europa Boundary Test: Information Recovered, Action Not Realized}
\begin{figure}[!t]
\centering
\includegraphics[width=0.85\columnwidth]{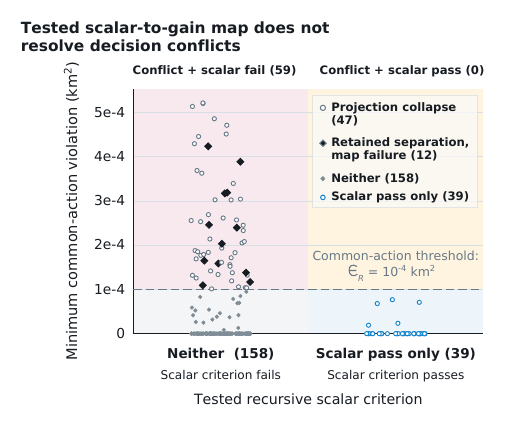}
\caption{\textbf{Recovered causal distinction does not guarantee acceptable
action realization.}
At $\varepsilon_R=10^{-4}\,\mathrm{km}^2$, all $59$ packet-conflict pairs fail
the prescribed scalar-to-gain test. Stored scalar values remain distinct
within every conflicting pair. Action projection maps $47$ pairs to the same
tested gain. The remaining $12$ retain distinct gains but at least one branch
is unacceptable. The $39$ scalar-pass pairs already admitted a common
acceptable packet-only action.}
\label{fig:europa_boundaries}
\end{figure}

At the controlled fork, both histories receive the same imposed
scheduler packet, while $r_k$ retains information from their distinct
earlier diagnostic histories. The unquantized scalar $r_k$ separates all
$59$ conflicting pairs (minimum difference $6.35\times10^{-6}$).
Since every history is individually feasible and the other packet fibers
admit common actions, $(\pi,r_k)$ permits acceptable selection on the
retained population. The prescribed gain map nevertheless resolves none of the $59$ conflicts. Projection assigns the same tested gain to $47$ pairs. The remaining $12$
receive distinct gains, with at least one unacceptable action per pair
[Fig.~\ref{fig:europa_boundaries}]. Projection changes the selected gain without quantizing the stored
scalar, demonstrating that information recovery does not guarantee acceptable action realization.

\subsection{IceBridge Decision Consequence: Information--Action Conflicts}
IceBridge uses $\pi(h)=d_k$ and $\widetilde\pi(h)=(d_k,r_k)$,
with exact equality at recorded precision. Identifiers and propagated estimates
are excluded. Requirements use the processed reference, not verified physical
identity. Of the current-packet groups, $27$ admit no common tested action.
Their optimized worst-case residual is
\begin{equation}
\widehat{\mathcal V}_{\pi,G}^{\star}\approx0.1494\,\mathrm{km}^2.
\label{eq:icebridge_packet_minimax}
\end{equation}
Adding $r_k$ reduces the conflicts to four groups and the tested-grid residual
to $0.0030\,\mathrm{km}^2$. This is an information-capacity comparison: one common action is
optimized within each refined group. The continuous scalar law separately satisfies $73.69\%$ of
one-update requirements at its unprojected output.

The maximum-residual packet contains $173$ feasible histories. At its
regret-minimax common action $r=0.127$,
$153/173$ violate tolerance [Fig.~\ref{fig:operation_icebridge_2}\textbf{(A)}].
Relative to their individually optimal tested actions, $111$ lose depth and
gradient accuracy, $24$ depth only, and $38$ gradient only. For a current or
refined fiber $F$, define
\begin{equation}
 D_{\rm ref}(F):=\min_{r\in\mathcal R_G}\max_{h\in F}J(h,L(r))
 -\max_{h\in F}J_G^\star(h).
\label{eq:absolute_reference_gap}
\end{equation}
All retained fibers have $D_{\rm ref}(F)=0$, although the absolute-cost
and regret-minimax optima differ for the displayed packet. A difficult
history can set the aggregate benchmark while other histories lose
attainable accuracy, so aggregate non-degradation does not certify
decision sufficiency.

\subsection{IceBridge Dynamical Consequence: The Effect Outlives the Action}
\begin{figure}[!t]
\centering
\includegraphics[width=0.90\columnwidth]{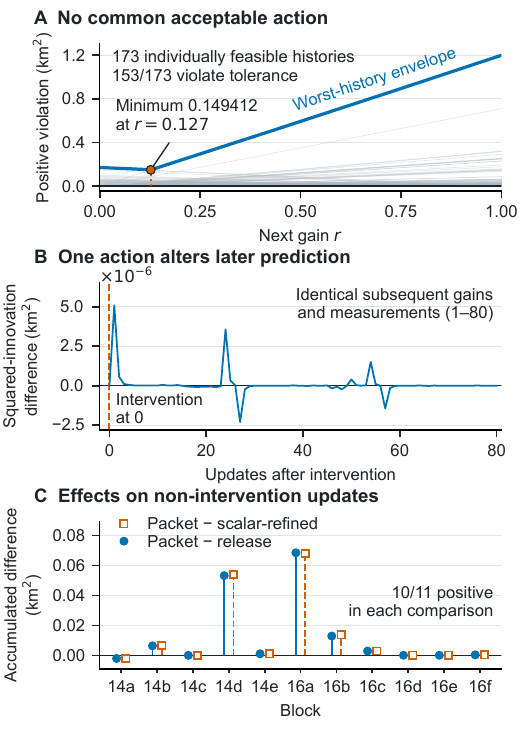}
\caption{\textbf{Unavoidable packet conflict can leave a prediction effect
after the differing action has ended.}
\textbf{(A)} The maximum-residual packet contains $173$ individually feasible
histories but no common acceptable tested action. At $r=0.127$,
$153/173$ histories violate tolerance.
\textbf{(B)} After one differing correction, subsequent squared innovations
can differ despite identical later measurements and gains. The resulting
squared-innovation difference can be positive or negative across histories.
\textbf{(C)} Repeated packet-collapse interventions increase accumulated
squared innovation on evaluated non-intervention updates in $10/11$
affected blocks in both comparisons. Actions are reference-informed,
but prediction scoring is reference-free. Measurement-lock
classifications remain unchanged.}
\label{fig:operation_icebridge_2}
\end{figure}

Paired replays compare the packet's common action with the nearest
history-specific acceptable tested action, assigned offline before replay.
Both arms start from the same inherited estimate and receive identical
measurements. After one differing correction, all later gains coincide.
On common measurement-update steps,
$\Delta\widehat x_t=A_e(r_t)\Delta\widehat x_{t-1}$ and
$\Delta\nu_t=-CA\Delta\widehat x_{t-1}$.
The single-intervention audit scores the following $80$ updates,
excluding the intervention. Prediction and measurement-lock outcomes
use the common measurement stream, not the processed reference
[Fig.~\ref{fig:operation_icebridge_2}\textbf{(B)}].

Under repeated intervention, actions remain fixed at the original conflict
times and are not reselected from altered trajectories. On evaluated
\emph{non-intervention updates}, gains and measurements coincide, yet the
packet-restricted choice yields larger accumulated squared innovation in
$10$ of $11$ affected blocks and smaller values in one. Total
packet-minus-release excess is approximately $0.1431\,\mathrm{km}^2$
[Fig.~\ref{fig:operation_icebridge_2}\textbf{(C)}].
The differing action is no longer applied at these updates, but its
effect remains in subsequent prediction.
Conditioning on $(d_k,r_k)$ similarly reduces accumulated mismatch in
$10$ of $11$ blocks, with packet-minus-refined excess approximately
$0.1441\,\mathrm{km}^2$. The prescribed scalar law does not uniformly
realize this advantage.

Of the $27$ packet conflicts, $21$ occur under quiet evidence
($d_k\leq0.10$), with unchanged measurement-lock classifications.
These assigned offline actions establish no class-wide downstream bound
or deployable release rule.
\section{Discussion and Limitations}
\label{sec:discussion}
\paragraph*{Failure before algorithm choice.}
Every retained history is individually feasible, yet the declared interface
can merge histories with no common acceptable next action.
Theorem~\ref{thm:decision_sufficiency} gives the exact worst-case violation
remaining after optimization over the entire deterministic packet-only policy
class. For estimation-error requirements, a positive value certifies forced
loss relative to history-specific attainable accuracy rather than failed
tuning. When a needed distinction survives causally but is removed by the
declared packet, the interface creates the obstruction by eliminating the
separation required for conditional action selection. Europa places that
information limit beside bounded, nominal-looking wrong-interface tracking
[Fig.~\ref{fig:europa_aliasing}\textbf{(C,D)}].
\paragraph*{Recovery without realization.}
Adding the scalar to Europa's packet restores selection feasibility on the
retained population, yet the prescribed gain map resolves none of the
conflicts [Fig.~\ref{fig:europa_boundaries}].
Projection changes the selected gain, not the stored scalar. Some pairs
receive the same gain, while others receive distinct gains with at least
one unacceptable action. No deterministic causal scheduler can repair a
causal fiber lacking a common acceptable action under the same actions
and requirements (Corollary~\ref{prop:causal_repair_boundary}).
Distinct packets may still require more sensitivity than a prescribed
Lipschitz rule supplies (Theorem~\ref{thm:information_action_separation}).
Memory can change the interface without guaranteeing sufficiency or
action realization.
\paragraph*{Learned schedulers and architectural scope.}
A learned memoryless scheduler remains in the packet-only policy class, so
training or optimization cannot recover a distinction absent from the packet.
A recurrent or sequence-dependent scheduler instead changes the information
interface and can escape a packet-level obstruction only if the distinction
survives causally, its representation preserves it, and its output map selects
an acceptable action. Candidate-indexed, multiple-hypothesis,
covariance-augmented, and learned-association methods can likewise preserve
distinctions absent from the original packet. Broadening the action family
instead changes the feasible decision set. Both modifications change objects
held fixed by the impossibility certificate.
\paragraph*{Aggregate masking.}
The positive IceBridge decision residual measures violations of
history-specific requirements. In contrast, $D_{\rm ref}=0$ establishes
that an optimally selected shared action preserves the worst-history
reference-cost benchmark. A difficult history can set that benchmark
while others incur avoidable loss. Scalar refinement reduces the
decision residual while $D_{\rm ref}$ remains unchanged. Aggregate
performance and decision sufficiency are therefore distinct certificates.
\paragraph*{The consequence outlives the correction.}
The fixed-time theorem does not imply a class-wide downstream prediction
penalty. Proposition~\ref{prop:conditional_downstream_footprint} gives a
conditional lower bound on future innovation differences for separated
acceptable scalar gains under fixed common replay schedules. It does not
determine the sign of the resulting cost change.
IceBridge confirms downstream effects after the differing action has ended
[Fig.~\ref{fig:operation_icebridge_2}\textbf{(B,C)}]. Individual effects
have both signs, so the replay establishes neither monotonic deterioration
nor a class-wide downstream bound.
\paragraph*{Visible normality is not dynamical sufficiency.}
Paired measurement-lock classifications remain unchanged even when the assigned
action alters subsequent prediction, including conflicts occurring under quiet
declared evidence. Europa, IceBridge, and the aggregate audit expose three
distinct forms of apparent normality: nominal diagnostics can coexist with
wrong physical tracking, unchanged measurement agreement with altered
prediction, and an unchanged worst-history aggregate with history-specific
loss. These mechanisms are not mathematically identical and should not be
conflated. An observer can continue agreeing with what it presently observes
while becoming less reliable about what comes next.

\paragraph*{Scope and design implications.}
The empirical certificates apply only to the retained populations and tested
finite gain families, not unseen histories or between-grid actions. Europa
provides reduced-order exact truth, but joint realizability of its imposed
matched packets under the unchanged front end is not asserted. IceBridge gives
reference-relative action requirements and offline, reference-informed action
assignments rather than verified physical identity or a deployable release
policy. The stability certificate covers measurement updates, not
prediction-only transitions, where earlier action-induced perturbations remain
in the inherited estimate. Neither outage failure nor catastrophic divergence
is established, and apparent measurement agreement before such an interval
does not certify reliable prediction through it. Escaping a certified conflict requires preserving more decision-relevant
information, admitting an action family containing a common acceptable choice,
or relaxing the requirement.
\section{Conclusion}
\label{sec:conclusion}

Observer scheduling can fail before policy design begins. If a prescribed
interface maps histories with no common acceptable action to the same packet,
every deterministic scheduler using that unchanged interface and action family
inherits the conflict. Learning, optimization, recurrence, and greater policy
complexity cannot recover a decision-relevant distinction absent from their
input. If that distinction survives in the causal transcript, a richer
interface may restore acceptable selection. If it does not, no deterministic
causal scheduler can distinguish the histories. Europa shows that bounded,
nominal-looking dynamics can coexist with sustained tracking of the wrong
physical interface. IceBridge shows that packet-restricted actions can alter
subsequent prediction after later gains and measurements coincide while coarse
tracking remains normal. Information lost at one decision can therefore change
what the observer predicts later without first producing a visible tracking
failure. The design implication is structural: preserve the distinctions the
decision requires, establish information sufficiency, and verify action
realization. More downstream sophistication cannot compensate for a distinction
already erased upstream. The first question is not \textbf{\textit{which algorithm
should act?}} It is \textbf{\textit{whether the declared information preserves
the distinction needed to determine the required action}}.
\bibliographystyle{IEEEtran}
\bibliography{observer_information_sufficiency_references}

\end{document}